# A 28nm Tactile-to-Control Processor Enabling 4.6-ms, 1.4-mJ/Loop Agile Reaction for Scalable Dexterous-Hand Sensing

Shuyuan Zhang[1*], Xizhu Chen[1*], Tengxun Ye[1], Yuan Yin[2], Yixuan Li[1], Hanqing Lu[1], Keyu Guo[1], Huazhong Yang[1], Yongpan Liu[1], Jiancheng Lai[2], Hongyang Jia[1]

*[1]Tsinghua University, Beijing, China*  *[2]Tachin Technology Co., Ltd, Beijing, China*

***Abstract:*** This work presents a 28nm tactile-to-control processor for low-latency reaction with scalable dexterous-hand sensing, supporting vision-based and taxel-array inputs. It features morphology-aware pruning for 1kHz contact monitoring, reconfigurable streaming-to-sparse dataflow reducing on-chip buffering by 3.3×, and QP-based force control with linear-scale latency. The prototype achieves a 4.6ms, 1.4mJ tactile-to-control reaction at 0.9V/520MHz, delivering 62× higher energy efficiency than a flagship AI MCU.

## 1. INTRODUCTION AND ARCHITECTURAL OVERVIEW

Tactile feedback enables embodied robots to regulate physical interactions at the contact interface [1, 2]. Today's dexterous hands mainly use two tactile sensing approaches: vision-based sensors offer high spatial resolution, whereas electronic taxel arrays enable distributed, large-area coverage. Fig. 1 shows a typical tactile-to-control workflow for dexterous manipulation [2] comprising three coordinated stages: always-on tactile monitoring, feature extraction for perception, and quadratic programming (QP)-based action control. Monitoring tasks, such as contact and slip detection, trigger perception and control as needed. Sophisticated manipulation requires a kHz-rate monitoring [3] and a sub-10ms sense-to-act pipeline [2, 4]; however, meeting these requirements is challenging for onboard robotic platforms under tight power and thermal budgets [5]. Moreover, as tactile sensing expands from fingertip devices to full-hand high-density coverage, and even whole-body artificial skins that enable more natural physical interaction, scalability in sensing area and sensor count becomes imperative [6]. This requirement on tactile-sensing scalability at low react-latency exceeds the capability of prior robotic accelerators focusing camera-based visual feedback [7, 8].

[*] Equal contributing authors.

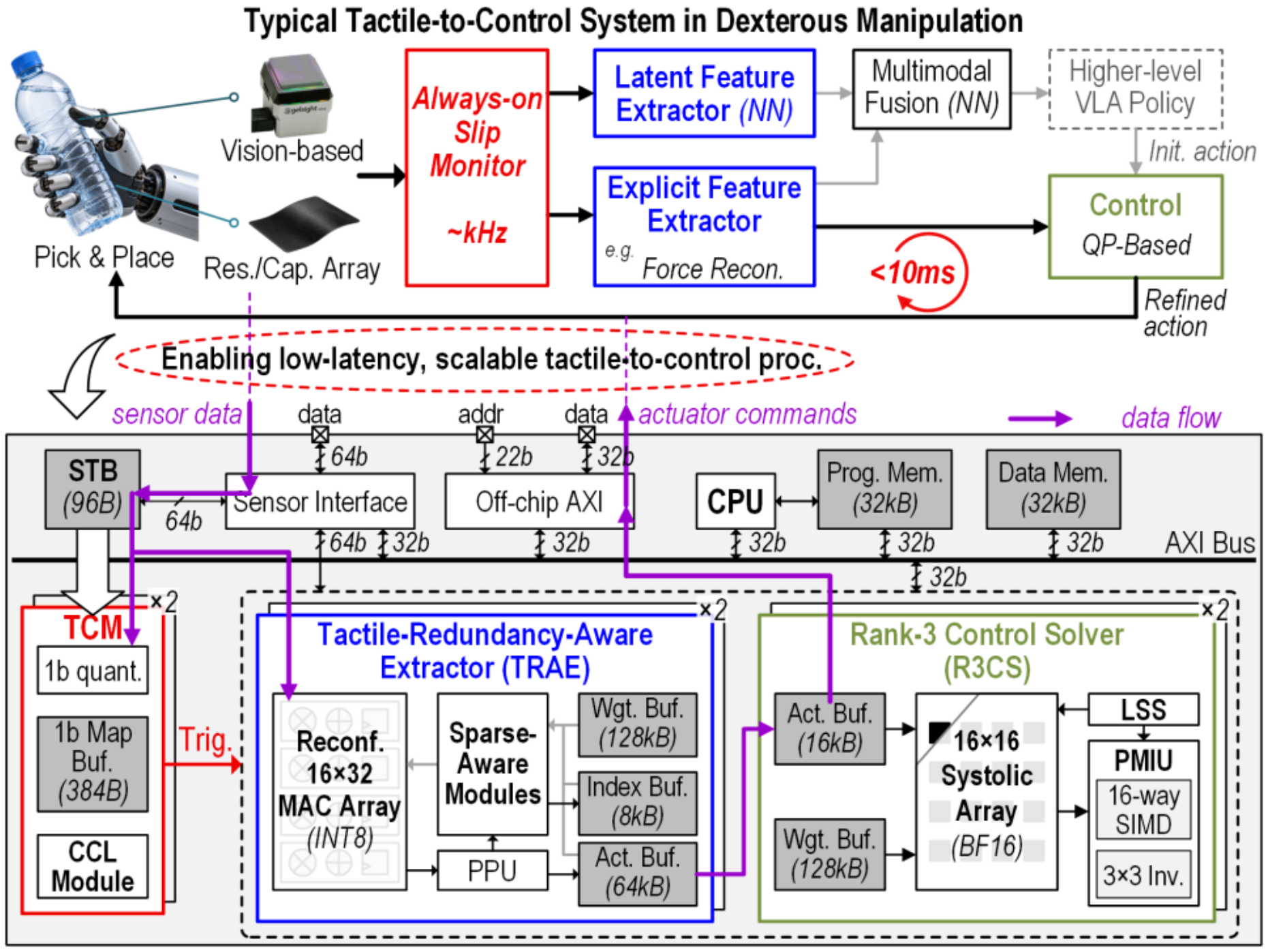

**Fig. 1: Typical tactile-to-control system in dexterous manipulation and proposed architectural diagram.**

Scaling low-latency tactile feedback under tight power budgets faces distinct challenges at each of the three stages, as shown at the top of Fig. 2, 3 and 4: 1) A key operator in always-on tactile monitoring, connected-component labeling (CCL) [9] dominates its latency due to sequential dependencies and irregular memory accesses. In slip detection, for example, CCL accounts for over 80% of execution time, resulting in a 21ms latency even on a flagship AI MCU [10] (21× the kHz-rate monitoring requirement); 2) Feature extraction exposes substantial channel-wise sparsity from tactile inputs with >70% redundancy, yet fixed dataflows tailored to exploit this sparsity bottleneck dense raw-input filtering, causing pipeline stalls and additional on-chip buffering that limit full-hand scalability; 3) QP-based control requires iterative Karush–Kuhn–Tucker (KKT) factorization with inter-column dependencies and cubic complexity in contact count, limiting real-time scalability. To address these challenges, this work presents a complete tactile-to-control processor supporting both vision-based and taxel-array tactile inputs with three key features: 1) highly parallel 1b preprocessing prunes active pixels at the cost of negligible task-tolerable region-feature distortion, reducing data-dependent transactions and enabling kHz-rate always-on monitoring at tens-of-mW power, fitting to estimated budgets for a full-hand electronic skin [11]; 2) the reconfigurable MAC-array enables both streaming input filtering without stalls and efficient channel-wise sparse inference, eliminating dense intermediate buffering and reducing peak buffer requirements by 3.3×; 3) exploiting the intrinsic rank-3 structure of KKT submatrices to recast inter-column-dependent $LDL^T$ factorization as matrix multiplications and parallel 3×3 inversions, enabling control-solver latency to scale linearly with contact count.

The bottom of Fig. 1 presents the proposed processor architecture and its inter-/intra-core dataflows. Tactile-to-control execution begins with a 96B streaming tactile buffer (STB), which continuously loads raw tactile data through a 64-bit sensor interface and feeds the tactile contact monitors (TCMs) for always-on monitoring. Upon a contact-state change (e.g., slip), TCMs trigger the tactile-redundancy-aware extractors (TRAEs) and rank-3 control solvers (R3CSs). From the next frame, the STB concurrently streams tactile data to TCMs and 16×32 INT8 MAC arrays in TRAEs; extracted features are then forwarded to R3CSs for fast QP-based control-signal generation. Dedicated sparsity-aware modules in each TRAE reconfigure its MAC array to generate and exploit sparsity without buffering dense intermediate features. For efficient KKT factorization, the R3CS combines a 16×16 BF16 systolic array, a programmable matrix inversion unit (PMIU), and a low-rank solve scheduler (LSS). Two instances of each core type support concurrent processing of vision-based and taxel-array tactile inputs, and both the TRAE and R3CS also support neural-network inference, enabling the tactile-to-control loop to integrate with a vision-language-action (VLA) policy and form a hierarchical system similar to GR00T [12]. The processor also integrates a RISC-V CPU [13] for top-level control.

## 2. MICRO-ARCHITECTURE AND CIRCUITS

Fig. 2 details the TCM for low-cost always-on monitoring. CCL scans the tactile map, sequentially assigning each active pixel to a connected region based on neighboring pixels and accumulating its point count and coordinate sums to derive the contact centroid. Although map reduction like downsampling can lower this data-dependent workload, it distorts contact boundaries or local connectivity, causing component splits or merges and degrading the resulting descriptors. TCM mitigates this issue through 1b tactile-map preprocessing and pruning of less informative pixels, a flow distinct from prior CCL accelerators [14]. Both vision-based and taxel-array tactile samples are 1b-quantized, downsampled once, and stored in a 384B map buffer. Then morphology-assisted, low-cost parallel logic preserves boundaries and restores connectivity via erosion, dilation, and edge extraction, suppressing fragmentation-induced splits and merges. This enables greater task-tolerable pruning than downsampling alone, reducing dependency-heavy CCL processing by 84% versus the original map. The component labeling (CC) detector and resolver then skip zero pixels, resolve intra-/inter-row label equivalences, and accumulate component statistics inline in the CC buffer to generate contact descriptors.

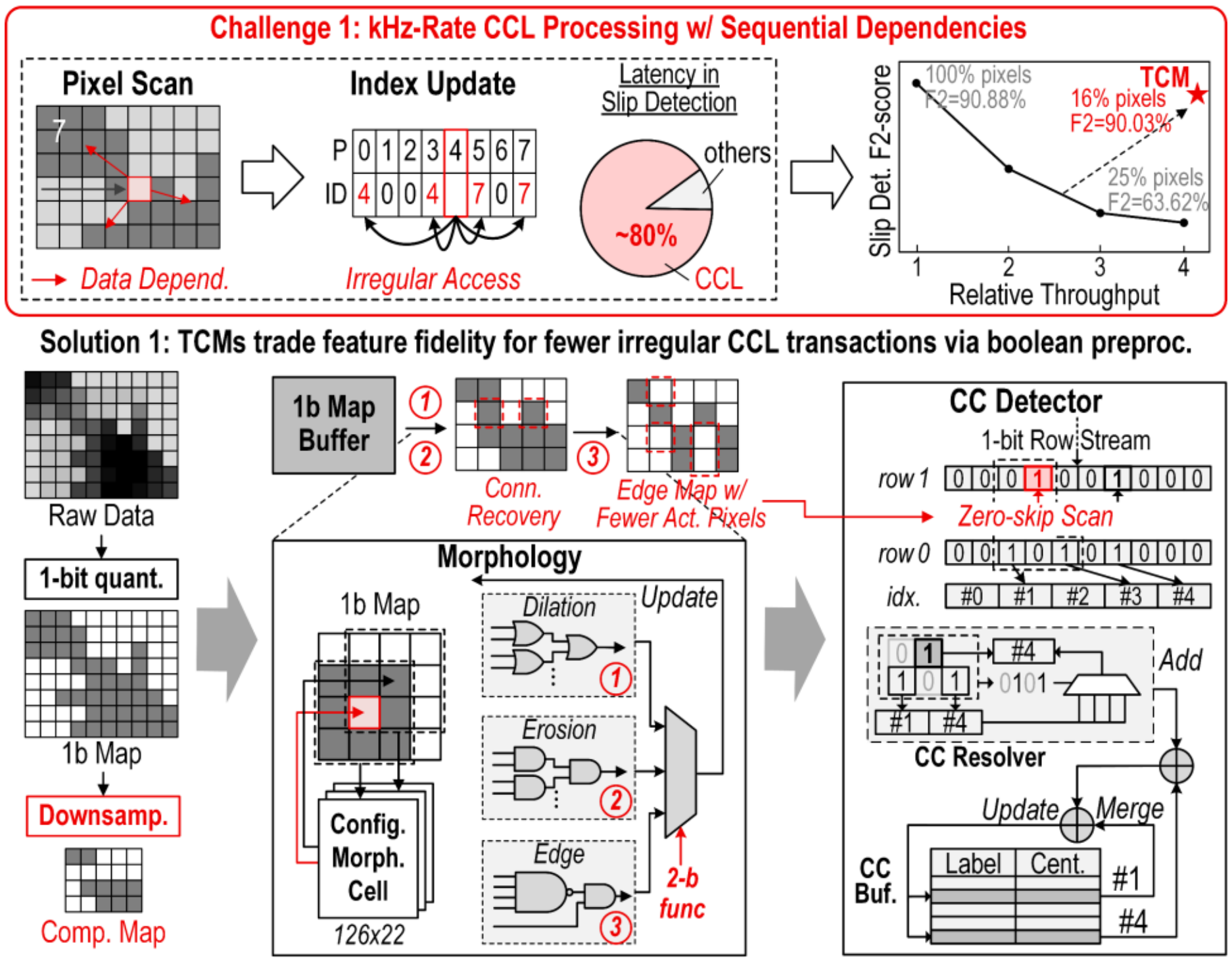

**Fig. 2: TCM for always-on monitoring with 1b tactile-map reshaping trading feature fidelity for fewer irregular CCL transactions.**

Fig. 3 illustrates TRAE, which reconfigures MAC-array data reuse between streaming filtering and channel-wise sparse inference. In weight-stationary (WS) stream mode, low-channel filters process 8-bit raw samples at input throughput without full-frame staging or reload. Switching to output-stationary (OS) mode makes partial sums resident instead, allowing inactive-channel skipping without irregular partial-sum placement. This change matches data reuse to each phase: continuous input consumption during filtering and local output accumulation during sparse inference. The post-processing unit (PPU) performs neural-network post-processing and zero detection for on-the-fly tactile dense-to-sparse (OTDS) conversion, eliminating dense intermediate buffering. OTDS groups 32 spatial elements per channel into one skipping unit, trading fine-grained skipping for shared indexing and control while retaining ~80% exploitable sparsity with <5% sparsity loss. The sparse encoder stores activity masks and execution metadata to guide the sparse adapter to issue only active-channel operands and skip inactive-channel iterations. For vision-based tactile force reconstruction [15], OTDS reduces MAC count by 2.7× and peak buffer requirements by 3.3× versus dense INT8 execution.

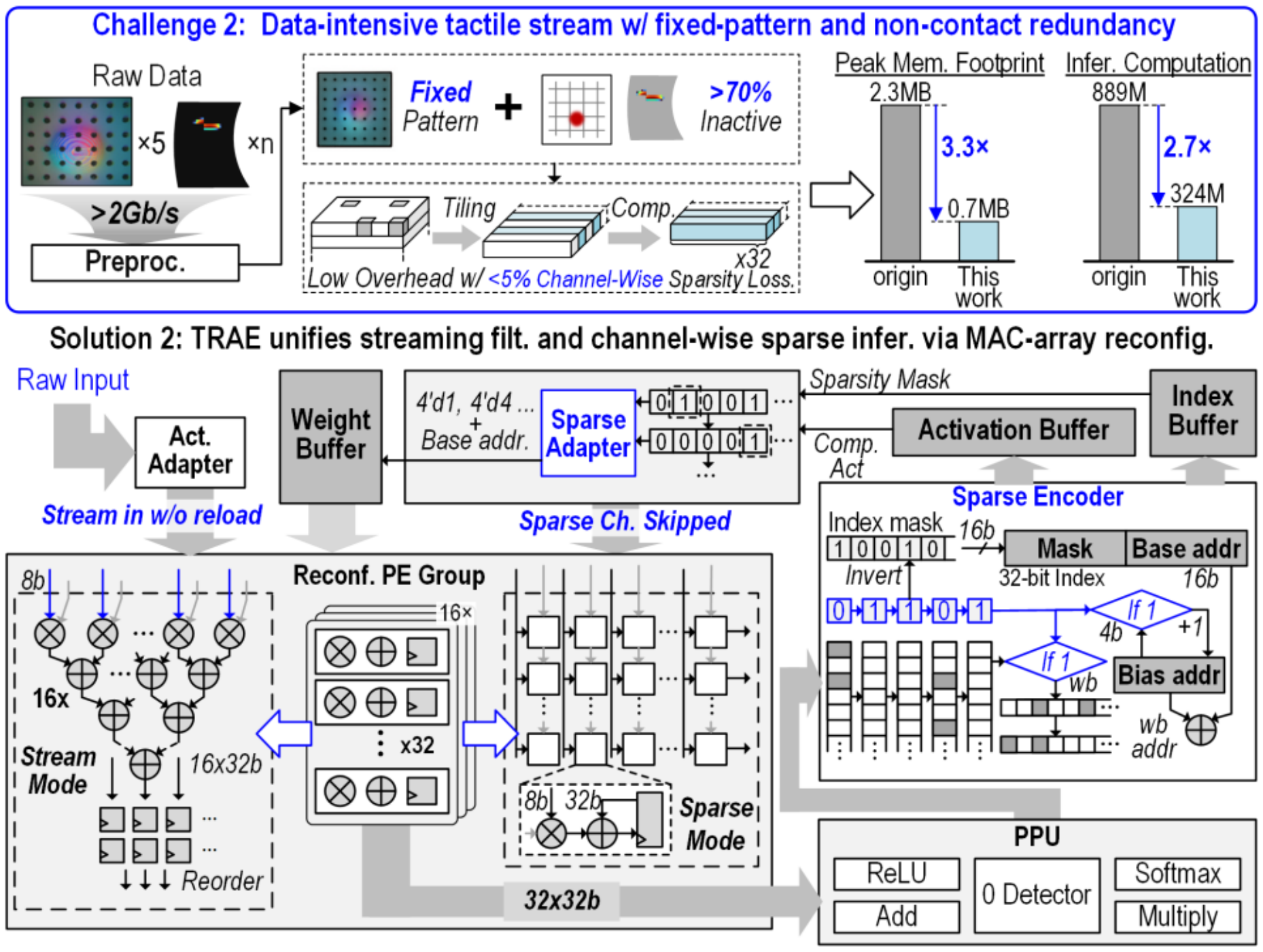

**Fig. 3: TRAE with reconfigurable on-the-fly tactile dense-to-sparse (OTDS) dataflow for reduced computation and memory footprint.**

Fig. 4 presents the R3CS and its rank-3-enabled KKT-decoupling scheme for QP-based action refinement over N 3-D contact forces (N is the contact count), with iterative KKT solves per QP solve. By isolating contact-separable friction terms in the KKT-derived Schur matrix via the Woodbury identity scheduled by the LSS, R3CS replaces dependency-heavy dense factorization with block-sparse matrix multiplications and 3×3 block inversions. However, the resulting small, block-sparse workloads impair array and memory utilization. To address this, nonzero 3×3 blocks are densely packed in the buffers and streamed to a 16×16 OS systolic array by the tile dispatcher alongside control signals that gate idle PEs, reducing storage and switching overhead. The PMIU reuses a programmable 16-way SIMD datapath for symmetric 3×3 inversions from six independent entries and neural-network post-processing. To preserve accuracy, the array uses BF16 multiplication with FP32 accumulation, and the first two PMIU SIMD stages perform addition and multiplication in FP32. Consequently, R3CS latency scales linearly with contact count and achieves a 21× speedup at 8 contacts.

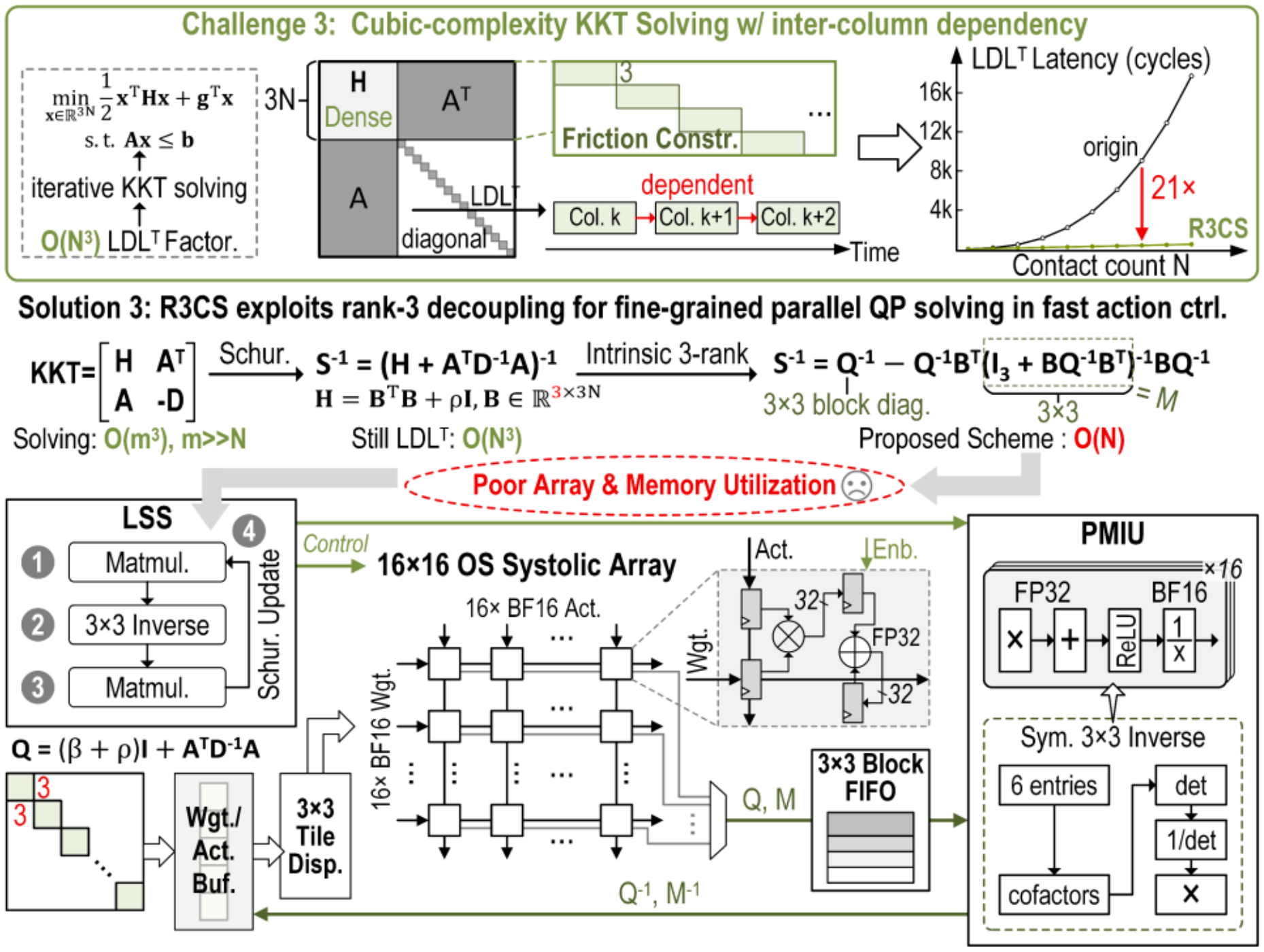

**Fig. 4: R3CS with rank-3-enabled KKT decoupling and structure-aware hardware mapping.**

## 3. PROTOTYPE AND MEASUREMENTS

Fig. 5 summarizes the measurement results and demonstrations of the prototype in 28nm CMOS. The area breakdown shows that the on-chip memory occupies less than 30% of the die area owing to TRAE. The voltage-scaling results present the energy efficiency of the TRAE and the R3CS under both dense workloads and realistic application-derived sparsity patterns. The prototype is evaluated on three representative tactile-driven dexterous-hand tasks at 0.9V and 520MHz. For slip detection (SD) [9], a MuJoCo physics simulator [16] applies a $3g$-equivalent force to a grasped cylinder to emulate a simplified hammer-swing acceleration disturbance, where $g$ denotes the gravitational acceleration. This and later pick-and-place test use a simulation model of our custom-built dexterous hand with full-hand 32×32 taxel sensing, calibrated with real sensor data, as shown in Fig. 7. Under identical conditions, TCM achieves sub-ms response latency, thereby reducing the slip displacement to one-third that of the STM32N6 [10] baseline. With the same slip displacement, the proposed processor requires only about 0.8× the grip force required by the STM32N6, enabling gentler manipulation. On the corresponding benchmark datasets, the prototype achieves 44× and 442× speedups over the STM32N6 for force reconstruction (FR) [15] and grasp-pose generation [17], respectively, with negligible accuracy loss. All three tasks execute fully on-chip without external memory access, and the reported latencies include data transfer time.

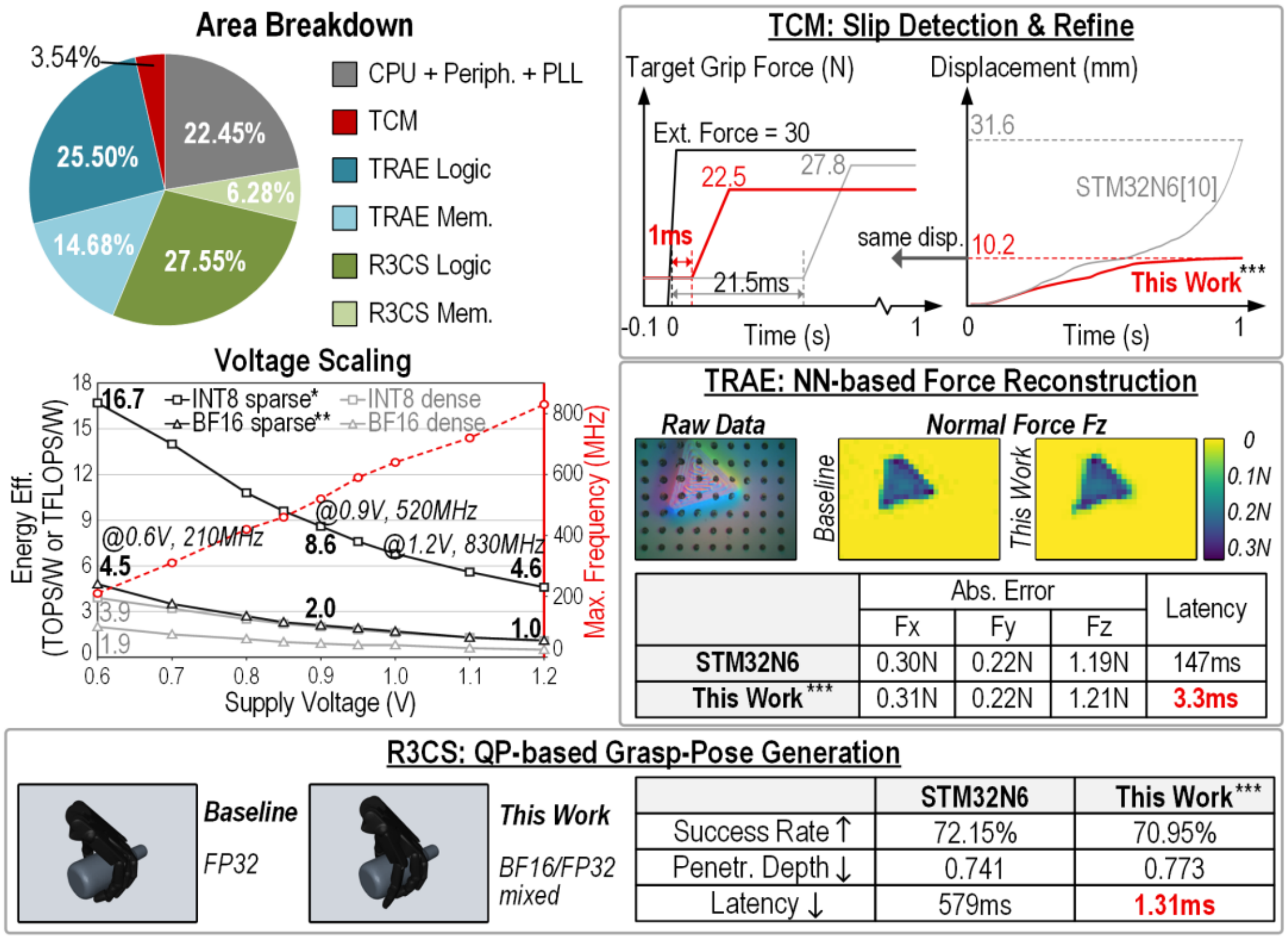

| | Abs. Error | | | Latency |
| --- | --- | --- | --- | --- |
| | Fx | Fy | Fz | |
| **STM32N6** | 0.30N | 0.22N | 1.19N | 147ms |
| **This Work***** | 0.31N | 0.22N | 1.21N | **3.3ms** |

| | STM32N6 | This Work*** |
| --- | --- | --- |
| Success Rate ↑ | 72.15% | 70.95% |
| Penetr. Depth ↓ | 0.741 | 0.773 |
| Latency ↓ | 579ms | **1.31ms** |

*Dense weights & 75%-sparse activations. **80%-sparse weights & 80%-sparse activations. ***@0.9V, 520MHz, fully on-chip

**Fig. 5: Prototype measurements and tactile-driven task demonstrations.**

To further demonstrate the proposed processor’s effectiveness for dexterous manipulation, Fig. 6 shows a hardware-in-the-loop pick-and-place test in MuJoCo with random disturbances, combining SD, FR, and force control (FC) [18] in a tactile-to-control loop. Due to difficulties in integrating a suitable vision-based tactile-sensor model into MuJoCo, its force reconstruction is emulated by injecting chip-measured reconstruction errors and latency into simulated forces. At the nominal voltage of 0.9V, the prototype achieves 4.6-ms end-to-end latency and 1.4-mJ energy consumption per tactile-to-control loop, delivering task performance comparable to Jetson Thor with approximately 78× higher energy efficiency. Performing always-on slip monitoring at 1kHz, the prototype consumes 50mW at 0.9V/50MHz, comparable to a full-hand electronic skin [11]. Compared with state-of-the-art edge-AI processors, the prototype achieves higher peak system energy efficiency than prior processors, while supporting both QP and linear solving. The proposed processor supports sub-10ms full-hand tactile-to-control feedback within an air-cooled thermal budget (<1W), demonstrating its potential for on-hand deployment.

**Pick & Place Task Demonstrations**

| | [10] | Thor | This Work |
|---|---|---|---|
| **Ctrl. Latency** (ms) | 747 | 5.1 | **4.6** |
| **Energy Eff.** (mJ/loop) | 87.5 | 109.0 | **1.4** |
| **Task Perf.** (Success Rate) | 0.58 | 0.92 | **0.91** |

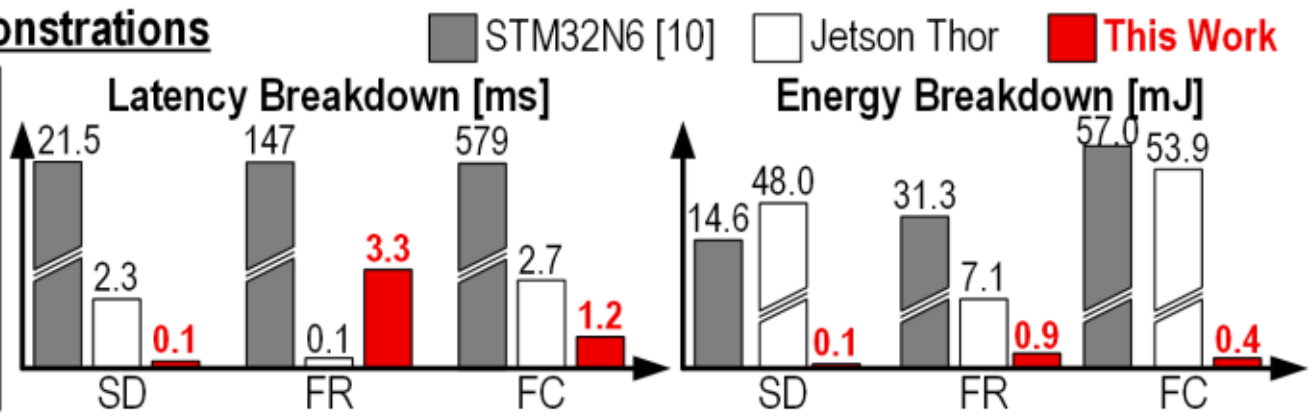

| | ISSCC'26 [10] | ISSCC'26 [19] | VLSI'26 [8] | ISSCC'26 [20] | JSSC'26 [21] | **This Work** |
|---|---|---|---|---|---|---|
| **Technology (nm)** | 16 | 16 | 55 | 28 | 28 | **28** |
| **Application** | Edge Inference | Always-on Vision | VLA-based Robot Ctrl. | Generative AI | Micro-robotic Perception | **Dexter. Manip. w/ Tactile Feedback** |
| **Die Area ($mm^2$)** | 17.5 | 4.20 | 12.96 | 20.25 | 3.425 | **8.82** |
| **Supply Voltage (V)** | Not Reported | 0.52-0.9 | 0.8-1.2 | 0.68-0.9 | 0.6-1.2 | **0.6-1.2** |
| **Frequency (MHz)** | 800/1000 | 90-830 | 102-240 | 50-250 | 150-650 | **210-830** |
| **Power (mW)** | 94 | 3.9-11.5 | 53-221 | 134-1277 | 24-560 | **25-981 (50mW)** [1)] |
| **Data Format** | INT8/16, FXP8/16 | INT4, INT8 | INT4, INT8 | INT4, INT8 | INT8, FP8, BF16 | **INT8, BF16** |
| **Peak Perf. (TOPS or TFLOPS)** | 0.6 | 1.465 | 0.5 | 4.1 (8b)<br>16.4 (4b) | 1.33 (8b)<br>0.67 (16b) | **0.42-1.66 (8b)** [2)]<br>**0.21-0.83 (16b)** |
| **Energy Eff. for NN (TOPS/W or TFLOPS/W)** | 3 (INT8) | 16.3 (4b) [3)] | 18.4 (4b) | 6.83 (8b)<br>27.3 (4b) | 11.0 (8b) [4)]<br>5.04 (16b) [4)] | **4.6~16.7 (8b)** [2)]<br>**1~3.8 (16b)** [5)] |
| **Tactile-to-Control Pipeline** | | | | | | |
| **Solver Support** | General | - | - | - | Linear Solver | **QP & Linear Solver** |
| **Feedback Latency (ms)** | 747 | - | 6.66 [6)] | - | - | **4.6** [7)] |
| **Energy Eff. (mJ/loop)** | 87.5 | - | 12.74 [6)] | - | - | **1.4** [7)] |

1 MAC=2 Ops. 1) 1kHz slip monitoring @0.9V, 50MHz. 2) Dense weights & 75%-sparsity activations. 3) 50% sparsity. 4) 50%-sparsity weights & 80%-sparsity activations. 5) 80%-sparsity weights/activations. 6) 16-chip, do not support tactile 7) @0.9V, 520MHz.

**Fig. 6: End-to-end pick-and-place task demonstration with a dexterous hand and comparison with state-of-the-art edge-AI processors.**

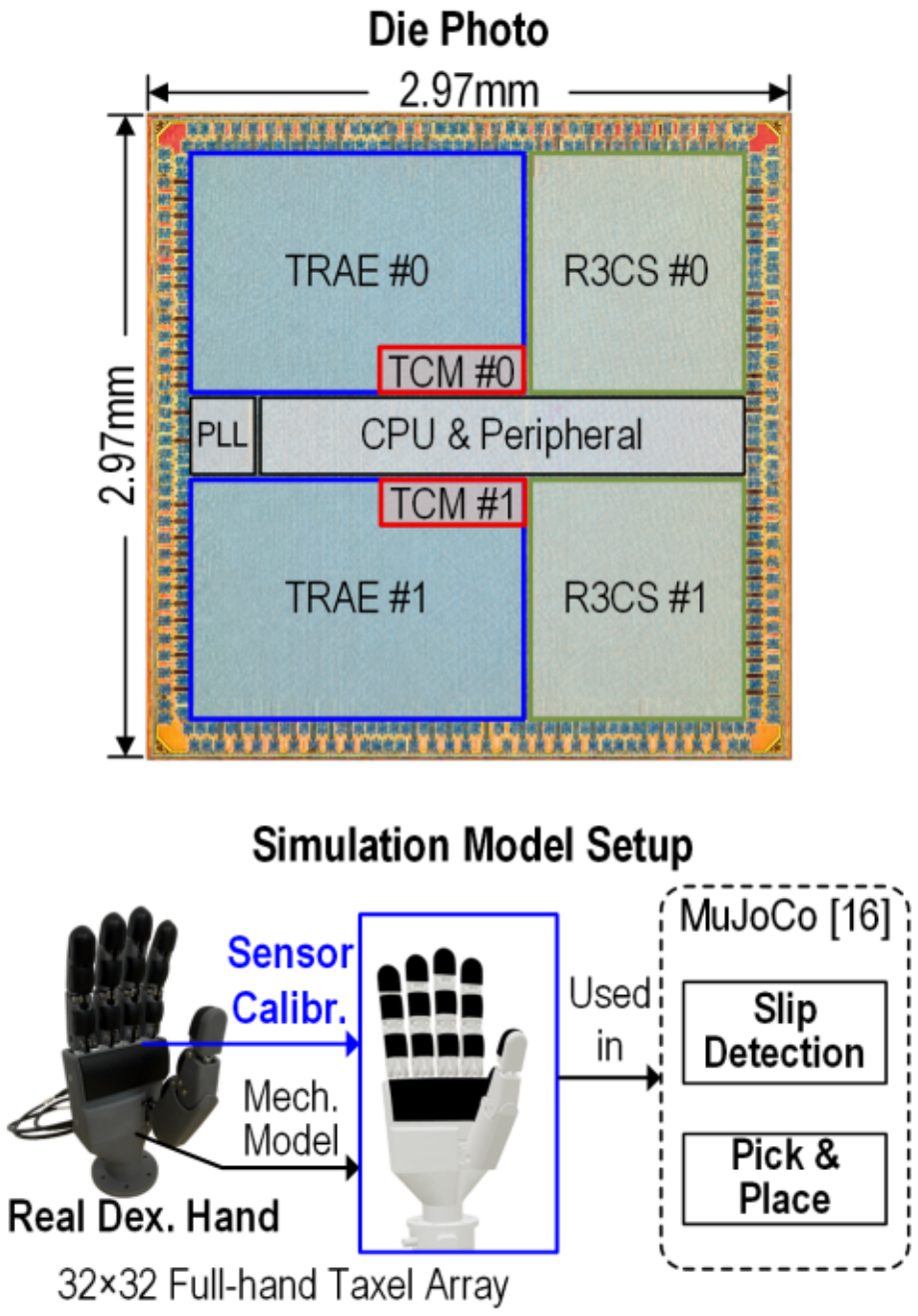

| Chip Summary | |
| --- | --- |
| Technology | 28nm CMOS |
| Chip Area | 2.97 × 2.97 $mm^2$ |
| On-Chip SRAM | 1008 kB |
| Supply Voltage | 0.6-1.2 V |
| Application | Dexterous Manipulation w/ Fast On-Hand Tactile-to-Control Feedback |
| Supported Tactile Modalities | Vision- / Array-Based Tactile Sensing<br>↓<br>Slip / Force / Texture & Latent Embeddings |
| Monitoring Power | 50 mW, 1ms<br>@0.9V, 50MHz |
| Tactile-to-Control Latency | 4.6 ms<br>@0.9V, 520MHz |
| Tactile-to-Control Energy | 1.4 mJ/Loop<br>@0.9V, 520MHz |

**Fig. 7: Die photo, simulation model setup with real sensor calibration and chip summary.**

**Acknowledgement:**

This work is supported in part by NSFC Grant 62374101. The corresponding author is Hongyang Jia.

**References:**

[1] Wistreich, et al., “DexSkin: High-Coverage Conformable Robotic Skin for Learning Contact-Rich Manipulation,” Conf. on Robot Learning (CoRL), pp. 769-793, Sept. 2025.

[2] Lin, et al., “PP-Tac: Paper Picking Using Omnidirectional Tactile Feedback in Dexterous Robotic Hands,” Robotics: Science and Systems (RSS), Paper 56, June 2025.

[3] Funk, et al., “Evetac: An Event-Based Optical Tactile Sensor for Robotic Manipulation,” IEEE Transactions on Robotics (T-RO), vol. 40, pp. 3812–3832, 2024.

[4] Xue, et al., “Reactive Diffusion Policy: Slow-Fast Visual-Tactile Policy Learning for Contact-Rich Manipulation,” Robotics: Science and Systems (RSS), Paper 52, June 2025.

[5] Huang, et al., “Enabling the Robotic Revolution: Bridging Performance Gap Between Present and Future,” IEEE/JSAP Symp. on VLSI Technology and Circuits, pp. 1-3, June 2026.

[6] Yang, et al., “A Body-Scale Robotic Skin Using Distributed Multimodal Sensing Modules: Design, Evaluation, and Application,” IEEE Trans. on Robotics, vol. 41, pp. 96-109, 2025.

[7] Zhang, et al., “A 94Hz Inference and 7.4mJ/Epoch Fine-Tune Edge SoC for Diffusion-Based Robot Manipulation with Speculation and Disturbance Enhancement,” Symposium on VLSI Technology and Circuits (VLSI), Paper C13-4, June 2025.

[8] Wang, et al., “A Scalable Vision-Language-Action Edge Processor with Token Filtering and Hybrid Processing-Near-Memory for 6.7-ms Perception-to-Action Latency in Robot Control,” IEEE/JSAP Symposium on VLSI Technology and Circuits (VLSI), Paper C21.4, June 2026.

[9] Ayral, et al., “Reactive Slip Control in Multifingered Grasping: Hybrid Tactile Sensing and Internal-Force Optimization,” IEEE Int’l Conf. on Robotics and Automation (ICRA), 2026.

[10] Desoli, et al., “The STM32N6 Microcontroller: Enabling Intelligent Edge AI for IoT and Beyond,” IEEE Int’l Solid-State Circuits Conf. (ISSCC), pp. 300-302, Feb. 2026.

[11] Ozaki, et al., “Self-Rerouting Sensor Network for Electronic Skin Resilient to Severe Damage,” Nature Communications, vol. 16, Art. no. 1196, 2025.

[12] Bjorck, et al., “GR00T N1: An Open Foundation Model for Generalist Humanoid Robots,” arXiv preprint arXiv:2503.14734, Mar. 2025.

[13] Schiavone, et al., “Slow and Steady Wins the Race? A Comparison of Ultra-Low-Power RISC-V Cores for Internet-of-Things Applications,” IEEE Int’l Symp. on Power and Timing Modeling, Optimization and Simulation (PATMOS), pp. 1-8, Sept. 2017.

[14] Kong, et al., “A Low-Latency Multi-Touch Detector Based on Concurrent Processing of Redesigned Overlap Split and Connected Component Analysis,” IEEE Trans. on Circuits and Systems I: Regular Papers, vol. 67, no. 1, pp. 166-176, Jan. 2020.

[15] Helmut, et al., “Learning Force Distribution Estimation for the GelSight Mini Optical Tactile Sensor Based on Finite Element Analysis,” IEEE/RSJ Int’l Conf. on Intelligent Robots and Systems (IROS), pp. 8553-8560, Oct. 2025.

[16] Todorov, et al., “MuJoCo: A Physics Engine for Model-Based Control,” IEEE/RSJ Int’l Conf. on Intelligent Robots and Systems (IROS), pp. 5026-5033, Oct. 2012.

[17] Chen, et al., “BODex: Scalable and Efficient Robotic Dexterous Grasp Synthesis Using Bilevel Optimization,” IEEE Int’l Conf. on Robotics and Automation (ICRA), pp. 1-8, May 2025.

[18] Ke, et al., “TacDexGrasp: Compliant and Robust Dexterous Grasping with Tactile Feedback,” arXiv preprint arXiv:2603.07040, Mar. 2026.

[19] Keller, et al., “Alpha-Vision: A Real-Time Always-on Vision Processor with 787µs Face Detection Latency in <5mW,” IEEE Int’l Solid-State Circuits Conf. (ISSCC), pp. 548-550, Feb. 2026.

[20] Kim, et al., “Revolver: Low-Bit GenAI Accelerator for Distilled-Model and CoT with Phase-Aware-Quantization and Rotation-Based Integer-Scaled Group Quantization,” IEEE Int’l Solid-State Circuits Conf. (ISSCC), pp. 534–536, Feb. 2026.

[21] Zhang, et al., “A Compact Energy-Efficient Unified Micro-Robotic Processor With Flexible Visual Perception,” IEEE J. Solid-State Circuits, vol. 61, no. 9, pp. 5054–5068, Sept. 2026.